\documentclass[
 reprint, 
 superscriptaddress, 
 amsmath, 
 amssymb, 
 aps, 
 ]{revtex4-2}

\usepackage{graphicx}
\usepackage{float}
\usepackage{textcomp}
\usepackage{xcolor}

\usepackage{multirow}
\usepackage{array}
\newcolumntype{P}[1]{>{\centering\arraybackslash}p{#1}}

\usepackage{longtable}
\usepackage{booktabs}

\usepackage{siunitx}
\usepackage{hyperref}
\hypersetup{
    colorlinks=true,
    citecolor=violet,
    linkcolor=orange,
    filecolor=magenta,
    urlcolor=cyan
}

\begin{document}

\title {A versatile laser-wakefield-accelerator beamline driven by a PW-class laser system}



\newcommand{\ELI}{ELI ALPS, The Extreme Light Infrastructure ERIC, Wolfgang Sandner utca 3, 6728 Szeged, Hungary}

\newcommand{\Szeged}{Doctoral School of Physics, Faculty of Science and Informatics, University of Szeged,\\
	9 Dóm tér, H-6720 Szeged, Hungary}

\newcommand{\Imperial}{The John Adams Institute for Accelerator Science, Imperial College London, Physics Department, Blackett Building, Prince Consort Road, London SW7 2AZ, United Kingdom}

\author{Ahmed Ali Jasim Ajam}
\affiliation{\ELI}
\affiliation{\Szeged}

\author{Sk Rakeeb}
\email{Sk.Rakeeb@eli-alps.hu}
\affiliation{\ELI}

\author{Zsolt L\'ecz}
\affiliation{\ELI}
\affiliation{\Szeged}

\author{Szil\'ard Majorosi}
\affiliation{\ELI}

\author{Adam Hughes}
\affiliation{\Imperial}

\author{D\'aniel Papp}
\affiliation{\ELI}

\author{Tamás Lucza}
\affiliation{\ELI}

\author{Mikhail Kalashnikov}
\author{Nóra Csernus-Lukács}
\author{Viktor Pajer}
\author{Levente Lehotai}
\author{János Bohus}
\affiliation{\ELI}

\author{Árpád Mohácsi}
\author{Arnold P. Farkas}
\affiliation{\ELI}

\author{Balázs Erdőhelyi}
\affiliation{\ELI}

\author{Szabolcs Horváth}
\affiliation{\ELI}

\author{Kristóf Nacsa}
\affiliation{\ELI}

\author{Zulfikar Najmudin}
\affiliation{\Imperial}
\author{Roland S. Nagymihály}
\author{Christos Kamperidis}
\affiliation{\ELI}
\author{Nasr A. M. Hafz}
\email{nasr.hafiz@eli-alps.hu, nasrhafz@gmail.com}
\affiliation{\ELI}
\affiliation{\Szeged}


\date{\today}

\begin{abstract}
Advances in the development of compact terawatt and petawatt laser systems have led to significant results in the area of laser wakefield accelerators (LWFAs) and their potential applications.  
We present the design and commissioning experimental results of the ePW, a new LWFA beamline operating as an international user facility at the ELI ALPS Research Institute in Szeged, Hungary. Driven by the high-power HF-PW laser system, the ePW has demonstrated its capability of generating highly relativistic electron beams having a maximum energy, beam charge and divergence angle of $\approx$ 350 mega-electron volt (MeV), 7 pico-Coulomb (pC) and 5 milliradian (mrad), respectively, during its first commissioning phase. Housed within a two-meter thick radiation-shielded target area, the facility is engineered for future 10 Hz operation, a capability that will enable high-throughput applications. The ePW instrument is designed for versatile experimental configurations having two separate vacuum chambers for focusing-optic and gas target for supporting complex experiments, and is equipped with a comprehensive suite of electron beam monitors and plasma diagnostics. Complementary to the experimental effort, we have developed a new particle-in-cell simulation framework, called EXP-PIC which can incorporate Gaussian and Laguerre-Gaussian laser profiles fitted to the experimental measurements. 
This article details the instrument architecture, theoretical basis, simulation methodology, and presents the first electron beam acceleration results obtained from the ePW beamline.
\end{abstract}


\maketitle

\section{Introduction}
For over three decades, the laser wakefield accelerator (LWFA) has distinguished itself within the plasma and accelerator communities by sustaining acceleration gradients on the order of 10 GV/m — three to four orders of magnitude beyond those achievable in conventional RF-based linacs \cite{tajima1979, esarey2009}. This intrinsic property positions the LWFA as a compelling pathway toward compact, next-generation radiation sources. Recent state-of-the-art results include the generation of \qty{10} {GeV}-level electron beams from LWFA processes in \qty{20} {cm}-long plasma wave guides driven by petawatt-class laser systems \cite{A.Picksley24, LBNL2019, Maryland2025}, and the generation of $\approx$ 10 nm free-electron laser (XUV-FEL) radiation in the exponential gain regime from \qty{0.5} {GeV}-class LWFA electron beams in compact undulators \cite{wentao,hosokai2026}. On the other hand, splitting the driving laser beam onto synchronized multiple laser beams allowed sophisticated experiments such as all-optical electron injection \cite{jerome06}, nonlinear Compton scattering \cite{mirzaie2024}, dual beam generation and dual-color LWFA \cite{lisong2019, Karsch2024}. In order to further investigate the LWFA mechanism to explore its full potential and applications: e.g. to generate ever higher electron beam energies \cite{zsolt25}, produce high-flux secondary particles such as positrons \cite{sarri13}, hard X-ray photons \cite{colepnas}, and muons ($\mu$) \cite{caepmu}, there is a strong need to build more state-of-the-art PW laser driven LWFA facilities, for example at Extreme Light Infrastructure namely: ELI-Beamlines (Czech Republic), ELI-Attosecond Light Pulse Source (Hungary) and ELI-Nuclear Physics (Romania) and other places in Europe, China, Korea, Japan and the US. Here, we present a new LWFA instrument, the ePW beamline, which is driven by the HF (High-Field) PW laser system at ELI-ALPS. The ePW is currently operating at 1 Hz and 2.5 Hz burst modes and is foreseen to operate fully at 10 Hz repetition rate mode in the near future, upon the completion of HF-PW laser system upgrade to its full performance. The ePW beamline commissioning experiments have started in 2025 and the beamline is now serving the international community as a user facility through ELI-ERIC's regular calls for proposals. Being an international user facility that is open for the outside world is an additional advantage of the ePW beamline beyond small university-level and national facilities. In this paper, we present details for the ePW beamline as well as the experimental, theoretical and simulation results centered around the ePW experiments.

\section {Characteristics of the High-Field Petawatt (HF-PW) Laser Pulses}

The High Field Petawatt (HF-PW) laser system at ELI-ALPS Research Institute drives three experimental instruments located inside a radiation-shielded target area called the HTA. One beamline is dedicated for the generation of attosecond pulses through the surface high-harmonic generation (SHHG) mechanism. An experimental end-station, referred to as Ultra-fast Optics (UFO), is designed for strong-field physics research. The ePW beamline is the third experimental platform in the HTA and is designed for LWFA experiments. The ePW beamline itself consists of 4 vacuum chambers connected by tubes; two chambers are for two 45-deg steering mirrors, one chamber for the OAP focusing mirror and the last vacuum chamber is for the electron beam acceleration generation and diagnostics, Fig. \ref{HTA_schematic}. 
ELI-ALPS beamlines and end-stations operate as an international user facility, so the above-mentioned instruments are only accessible to the scientific community through ELI-ERIC regular user proposal calls \cite {elieric} The HF-PW laser system itself is designed to deliver laser pulses with energies up to 34 Joules, a pulse duration of 17 femtoseconds, and repetition rates of up to 10 Hz. The laser system consists of an optical parametric chirped-pulse amplification (OPCPA)-based front end, an Öffner type stretcher, a series of multi-pass Ti:Sapphire amplifiers, and finally a vacuum grating compressor. The laser system has been experimentally operated at output powers of 400 TW and 700 TW, demonstrating outstanding pulse energy stability with root-mean-square (rms) fluctuations of \(0.66\%\) at \(2.5~\mathrm{Hz}\) and \(1.08\%\) at \(10~\mathrm{Hz}\), respectively \cite{Nagymihaly:23}. Following amplification, the uncompressed laser beam is transported from the HF laser laboratory to the HTA target area. The beam transport system is a 25 meter-long vacuum tube (High-Field Beam Transport System (HFBTS)) in which the beam is first image-relayed from the last amplifier, and then expanded from an initial diameter of 8 cm to 18 cm using an aberration-compensated off-axis mirror telescope. Subsequently, the pulse is compressed in a folded four-grating compressor to a pulse duration of 21.3 fs at the compressor output, combined with a typical shot-to-shot pointing stability of $2.5 \mu$m \cite{roland26}. Here we would like to mention that recently, the HF-PW laser has been upgraded with a new front-end and with a more advanced laser head in the 14 J amplifier. This way, the 10 J pulses after the compressor can be shorter than 20 fs, have higher temporal contrast, and improved focal spot stability. Further energy increase of the laser pulses to the 25 J level will pave the way towards full exploration of the ePW beamline potential as mentioned earlier.  

There is a relatively long distance of about 60 meters from the laser pulse compressor up to the ePW acceleration chamber. The 20 cm (in diameter) laser beam is transported after compression inside a set of vacuum chambers (connected via tubes) containing a deformable mirror (DM), four steering mirrors and finally the ePW's OAP focusing mirror. Throughout this long vacuum transport, we setup multiple laser beam near-field (NF), far-field (FF) diagnostics as well as alignment targets. And to ensure the laser beam characteristics on target, we characterized the laser pulse using a D-shot R device at a laser diagnostics bench (LDB) located very close to the compressor chamber and inside the ePW acceleration/generation chamber (EGC) while the whole system (compressor, beam transport, ePW chamber) are all under high-vaccum similar to that of the real LWFA experimental condition. Figure \ref{dshot_laser} shows the laser pulse spectral intensity, phase, pulse duration characterization at both locations, LDB and EGC. The results are shown in the spectral {Figure \ref{dshot_laser}(a) and time domains {Figure \ref{dshot_laser}(b). The differences in the spectral distributions are attributed to the  sampling of the compressed pulses. The FWHM of the retrieved pulse gives a duration of 21.3 fs in LDB and 21.4 fs in EGC. Spatially resolved spectrum in the plane of the hemispherical aperture (used to reduce the laser beam size to fit onto a 14 cm diameter off-axis parabola) before the OAP is visualized in the horizontal cross-section in (c). Near-field intensity profile at the output of the last amplifier at 2.5 Hz repetition rate is shown in (d). Color coding for (c) and (d) is identical.
\begin{figure}[htb]
	\centering
	\includegraphics[width=1\linewidth]{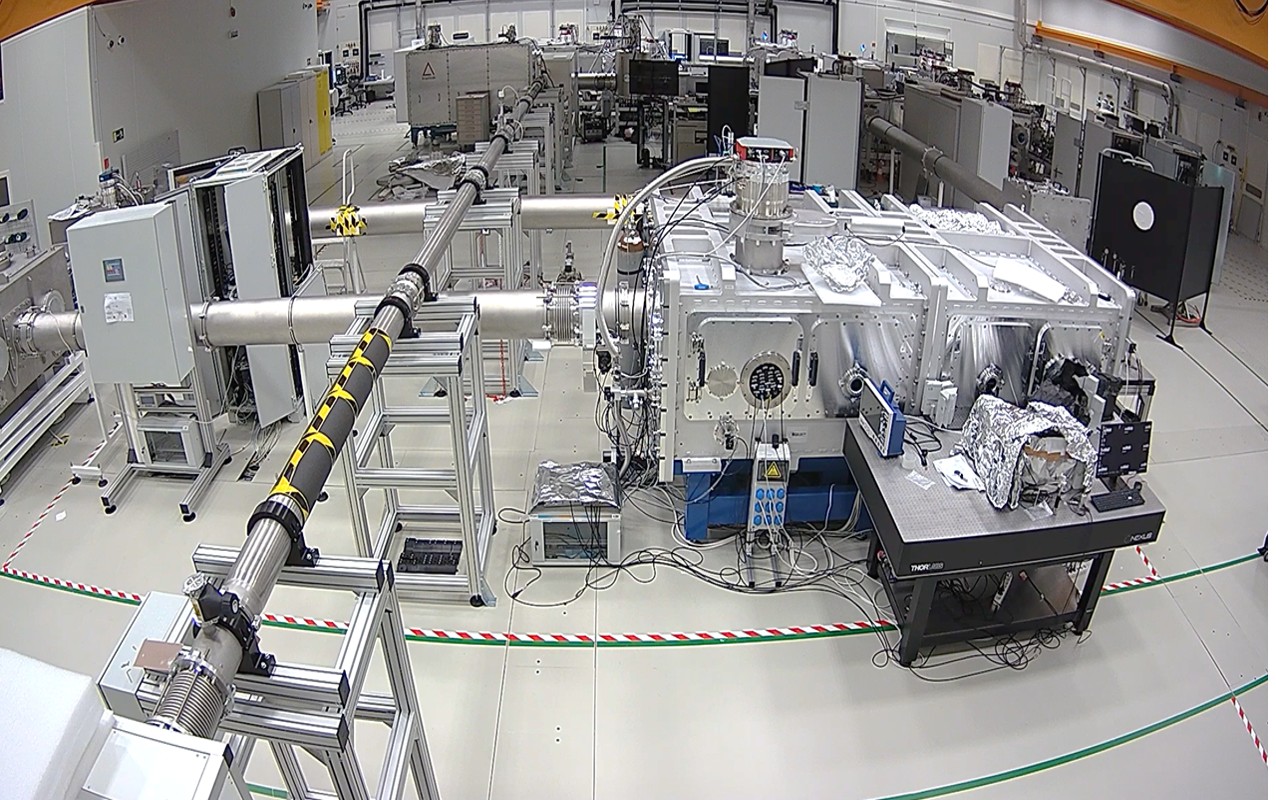}
	
	\caption{ Image of the ePW beamline's acceleration chamber in the radiation-shielded experimental area (HTA) of ELI ALPS.}
	
	\label{HTA_schematic}
\end{figure}
\begin{figure}[htb]
	\centering
	\includegraphics[width=1.0\linewidth]{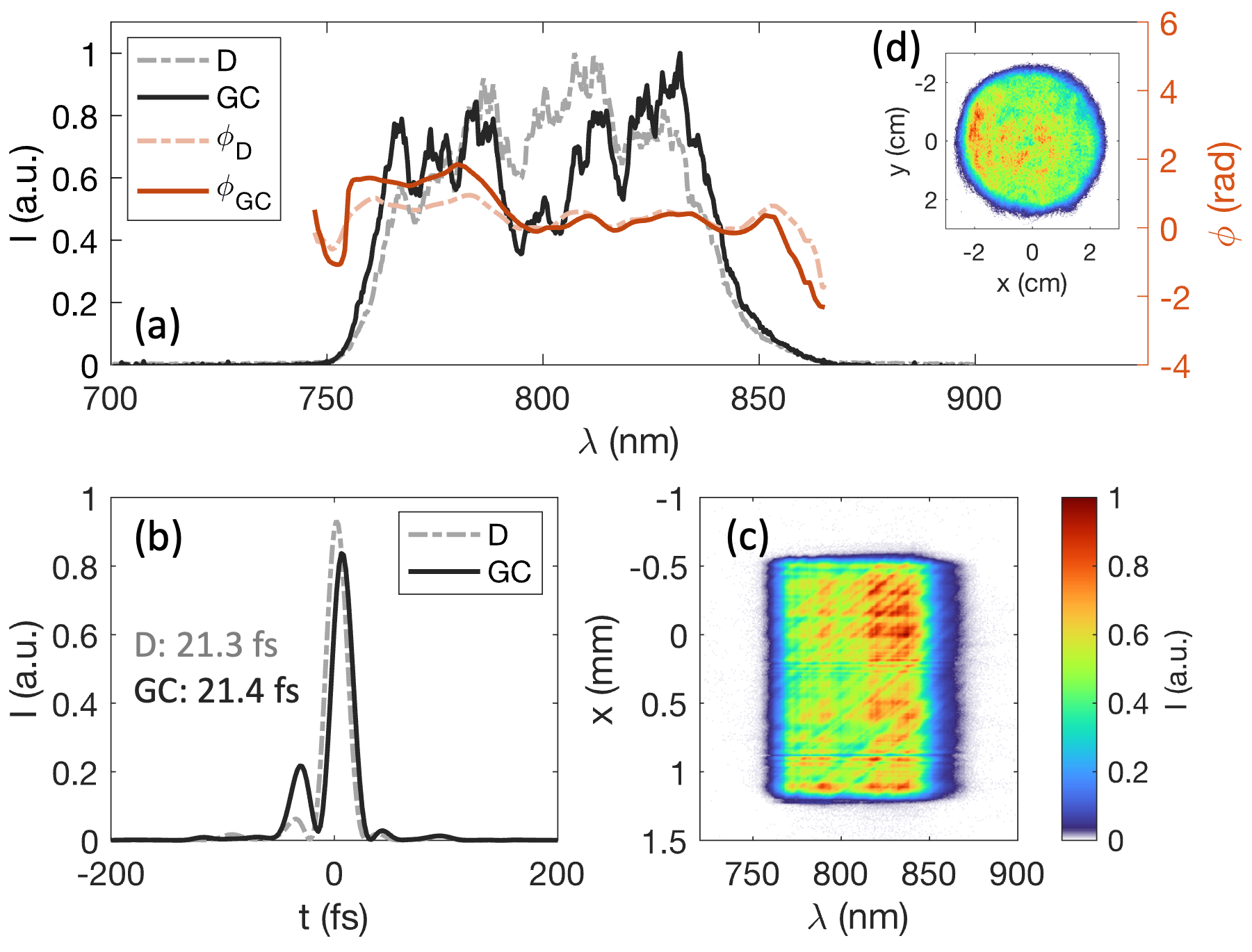}
	
	\caption{Results of a D-shot R device measurement in the laser diagnostic bench (LDB) and in the electron generation chamber (EGC)  shown in the spectral (a) and time domain (b). Difference in the spectral distributions is attributed to sampling of the compressed pulses. FWHM of the retrieved pulse gives a duration of 21.3 fs in LDB and 21.4 fs in EGC. Spatially resolved spectrum in the plane of the hemispherical aperture before the OAP is visualized in the horizontal cross-section in (c). Near field intensity profile at the output of the last amplifier at 2.5 Hz repetition rate is shown in (d). Color coding for (c) and (d) is identical.}
	\label{dshot_laser}
\end{figure}

\section{Engineering and Operational Aspects of the ePW Beamline}
The experiments in ePW beamline are operating under high-vacuum conditions with a base pressure of $\approx$ $10^{-7}$ mbar. An external large-scale vacuum pumping system infrastructure, vibrationally-isolated from the laboratory, was used for the initial evacuation (pre-vacuum) down to $\approx$ $10^{-3}$ mbar. The final vacuum level was achieved using 16 magnetically-levitated, low vibration turbo-molecular pumps installed at different sections of the experimental chambers. Details of this vacuum system are descried below. A centralized local computer network control system, details of which are also found below, was implemented in the ePW laboratory to enable remote and synchronized operation of the experimental hardware, including translation stages, gas supply system, Piezo-motors, and diagnostics cameras. Dedicated workstation computers were used for device control and data acquisition (DAQ), all interconnected through a network switch housed inside a radiation-shielded cabinet located far away from the acceleration chamber in order to minimize radiation (including EMP, electromagnetic pulses) exposure to the electronics during high-energy laser interaction with the plasma and electron beam generation.

\subsection{Vacuum System}
The primary mission of the vacuum system in the HTA area and the ePW beamline is to support propagation of the laser beams from the vacuum compressor up to the target area in high-vacuum (HV). In this short description, the layout and design of the ePW beamline vacuum sections and their pre-vacuum systems are explained. See layout below on (Figure~\ref{fig_vac}). 
\begin{figure*}[htb]
	\centering
	\begin{minipage}{.8\textwidth}
		\includegraphics[width=1\linewidth]{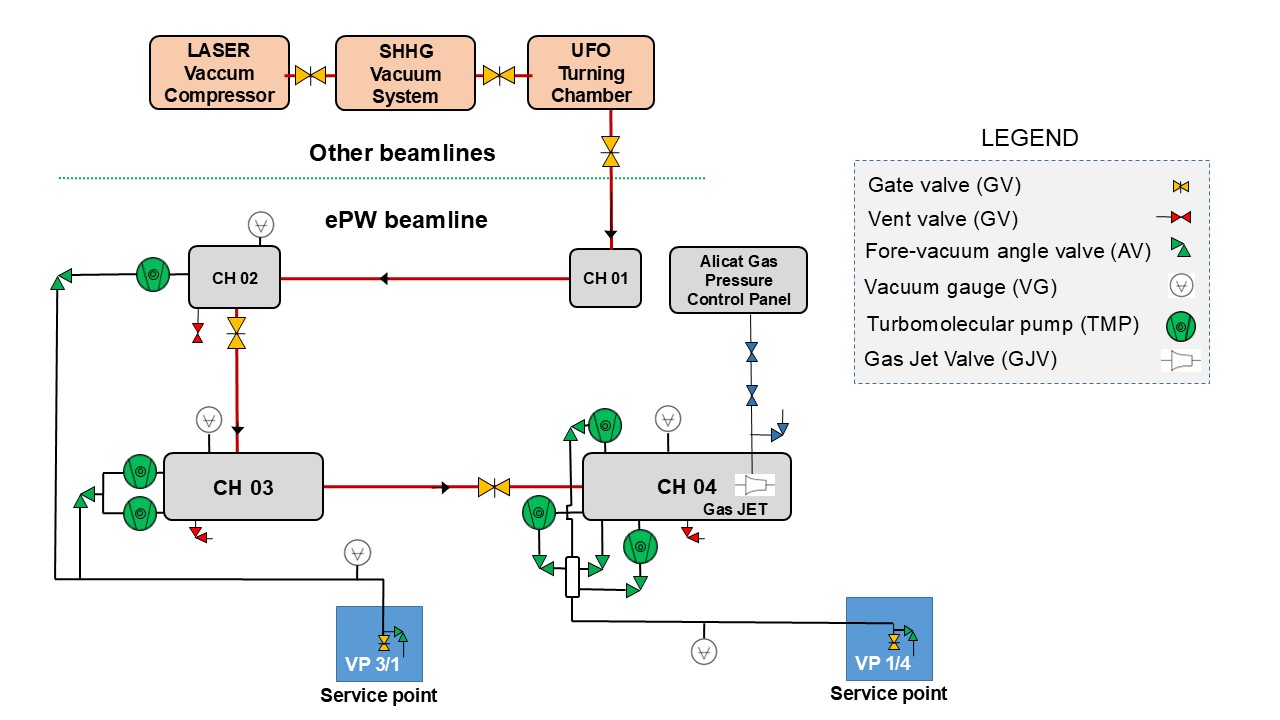}
		
		\caption{A schematic of the vacuum system of the ePW beamline. It contains currently six high-capacity turbo-molecular pumps and two independent pre-vacuum lines to feed the four vacuum chambers of the beamline. The operation of this vacuum system is fully automated via a vacuum control system equipped with HMI panel, also accessible from the control room outside the HTA laboratory.}
		
		\label{fig_vac}
	\end{minipage}
\end{figure*}
All items placed in the vacuum chamber (optical mounts, cables, translation stages, motors, etc) have to be HV compatible and oil free. The leak rate of the vacuum system and all the components are in the $10^{-9}$ mbar $\cdot$ l/s (millibar liters per second). The beamline can be divided into three vacuum sections, separated from each other by electro-pneumatic gate valves (VAT type) placed on the beam transport tube. The sections are connected to two independent fore-vacuum lines (VP3/1 and VP1/4), therefore, the gas load and frequent venting of the target chamber (CH04) do not affect the fore-vacuum level of the other two vacuum sections of the ePW beamline. The high capacity (more than 1000 $m^{3}$/h one by one) fore-vacuum pumps positioned on the engineering bridge (isolated mechanically from the laboratory), and the vacuum tubes contain flexible hydroformed bellows to eliminate the vibration completely from the chambers. For the same reasons, even the optical breadboard holders are connected to the chambers by edge-welded bellows. The fore-vacuum pressure at the turbopump’s inlet is in the range of $10^{-3}$ mbar, without gas load. There are two type of turbomolecular pumping arrangement in the beamline, Fig. \ref{fastpump} shows an example of this. 
\begin{figure*}[htb]
	\centering
	\begin{minipage}{.8\textwidth}
		\includegraphics[width=1\linewidth]{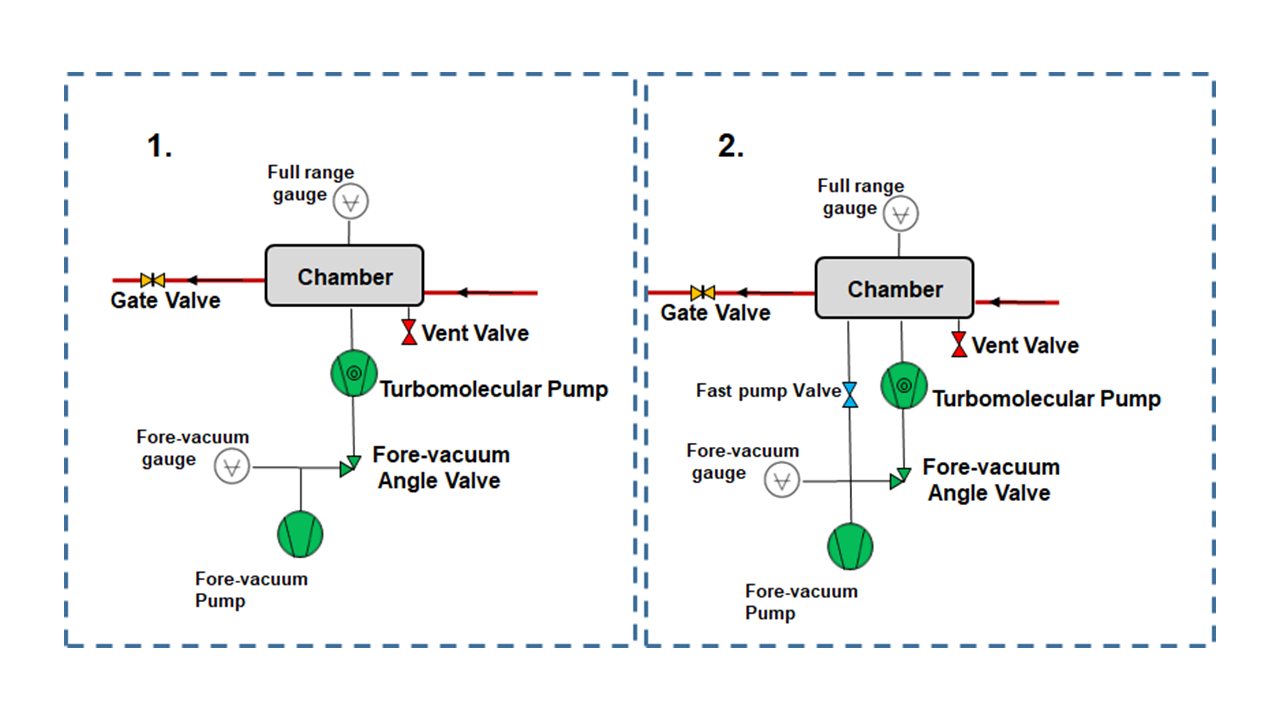}
		
		\caption{A schematic of the vacuum system with normal and fast pumping methods}
		
		\label{fastpump}
	\end{minipage}
\end{figure*}
In case of CH04 (the acceleration chamber where gas loads are higher) we installed a so called fast pump valve, with higher conductance, directly between the fore-vacuum and the chamber to speed up the pumping process from atmosphere. In the complete vacuum system during normal operation, the pressure is lower than $10^{-6}$ mbar. Pfeiffer HPT200 combination vacuum gauges are used for pressure measurement in the chambers and Pfeiffer PPT200 Pirani vacuum gauges are used in the fore-vacuum line. To reach the HV pressure in the first sections even during gas load in CH04, multiple magnetically levitated low vibration turbomolecular pumps (TMPs) are used on CH03 and CH04 chambers. The type of the turbomolecular pumps in the beamline are Edwards STP-iS2207 in the first and and STP-iXA3306C pumps in the other two vacuum sections. The latter type of pump has 3200 $l/s$ pumping speed at $10^{-3}$ mbar inlet pressure for N2 gas, but even 2800 and 2300 $l/s$ for Ar and hydrogen gases, respectively.

\subsection{Motion Control System}
The Motion control system of ePW consists of two Modular Multi-Axes phyMOTION Controllers from Phytron (see Figure~\ref{fig_motor_cont}) to control stepper motors and two NewFocus 8742 Picomotor controllers to control the motorized mirror mounts (see Figure~\ref{fig_control_system}). In both cases the controllers are connected to the local network, and their Ethernet interface is used for communication with a dedicated Siemens S7-1512 PLC (Programmable Logic Controller). The main task of the PLC is to maintain connection to the controllers, poll their status, keep track of command execution, provide Machine Protection System (MPS) functionality and to communicate towards the higher levels of the Control System. Charge-coupled-devices (CCDs) cameras are part of the data acquisition system but due to their high bandwidth requirement during image acquisition the communication with the cameras is handled by a dedicated computer in the ePW network (see Camera PC on Figure~\ref{fig_control_system}). The Control System consists of several software processes each of them fulfilling different tasks. There is one process that handles the communication with the PLC. There is one process for every device (stepper motors, and picomotors) that serve as software counterpart of the hardware. These are the processes that implement specialized behavior of the controlled hardware and add extra functionality. The Control System also includes a special process that is used as single point of entry for clients of the Control System (Scripts, and Graphical User Interfaces or GUIs). This process provides metadata regarding the devices under control and will implements Access Control in future releases.

\subsection{Local ePW Network}
On the network level the ePW system consists of one dedicated Virtual Local Area Network (VLAN) for the beamline. The devices are connected through a Cisco c9200-24p-4g-e network switch placed inside a radiation-shielded rack. The local ePW network is protected by a firewall that limits the in and outgoing network traffic to some well-defined connections. These include NoMachine remote desktop connection from the control room to the computers of ePW, data transfer to the facility's HPC (High Performace Computer) storage, and connection to and from the control system.
\begin{figure}[htb]
	\centering
	\includegraphics[width=0.6\linewidth]{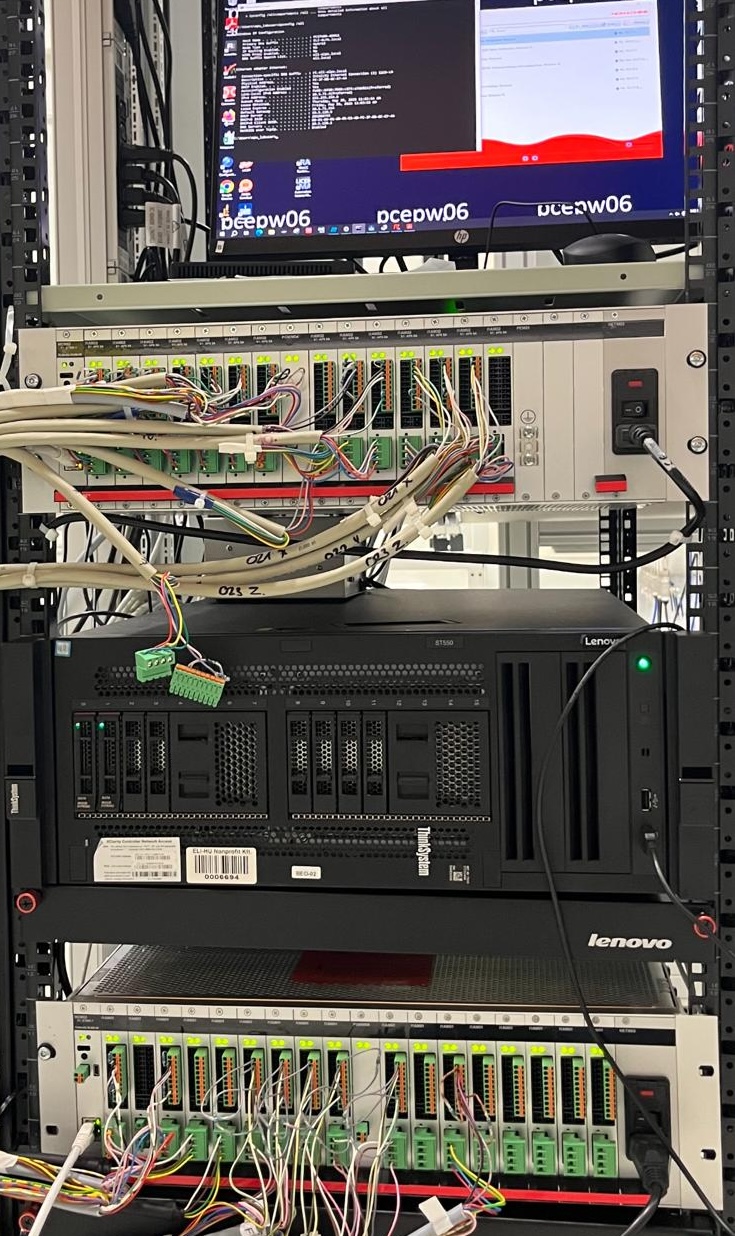}
	
	\caption{The motion control system of ePW. It consists of two modular multi-axes controllers  (phyMOTION$^{TM}$) from Phythron}
	
	\label{fig_motor_cont}
\end{figure}

\begin{figure}[htb]
	\centering
	\includegraphics[width=0.6\linewidth]{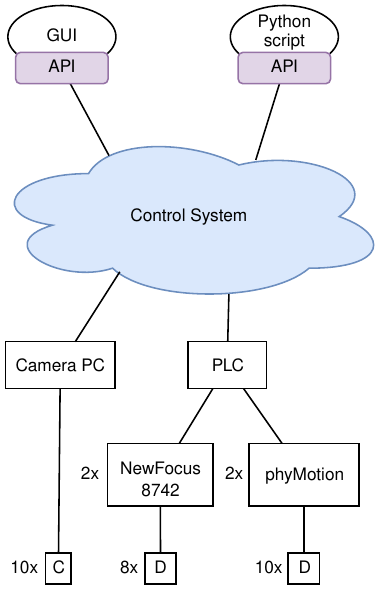}
	\caption{Control system overview}
	\label{fig_control_system}
\end{figure}
%








\section {Experimental Details and Results}

\subsection{LWFA Setup}
The ePW beamline is currently having two independent laser focusing geometries or f-numbers. The prime focusing optic, an f/\# 55 dielectric-coated OAP mirror that is $30 cm$ in diameter and having a focal length of $10 m$, it is installed in a separate chamber upstream from the acceleration chamber and producing a laser spot-size in vacuum of $\approx 60$  $\mu m$ (FWHM); experimental results from this configuration is a subject of near-future publication. 
The second focusing geometry (the subject of this paper) is an $f/\# 15$ dielectric-coated OAP located inside the ePW acceleration chamber itself (Fig. \ref{HTA_schematic}), having a diameter of $14 cm$ rather than the full optic aperture of $30 cm$ and its focal length is $2 m$. The main objective of using an apertured $f/\# 15$ OAP is to produce nC-level electron beams of several $100s$ of $MeV$ energies (VHEE, very high energy electrons) suitable for applications in the applied areas of radiation biology. A schematic of the experimental setup for the $f/\# 15$ configuration is shown in Figure \ref{setup04}; the apertured laser beam ($21.3 fs$, $3.36 J$, $14 cm$ diameter) is focused with an OAP ($20^o$ off-axis angle) onto a synchronized subsonic helium gas jet ($3 mm$ circular nozzle) target to create the LWFA process and generate the electron beam. The propagated laser beam, post interaction, is blocked (and dumped) from reaching e-beam detection system with a $20 \mu m$ aluminum foil.
\begin{figure*}[htb]
	\centering
	\includegraphics[width=1\linewidth]{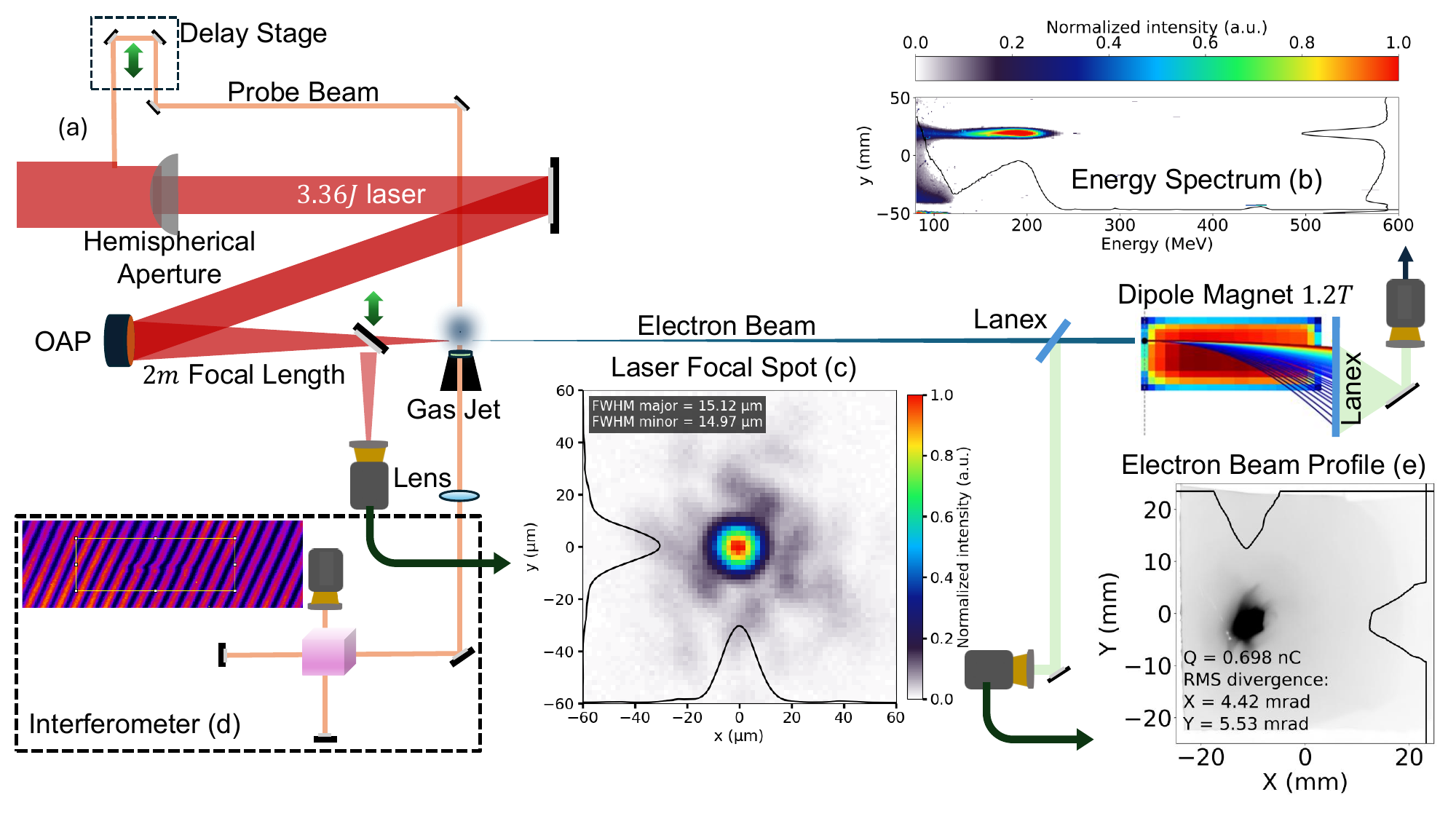}
	
	\caption{Schematic of the ePW LWFA setup using the f/15 OAP in ePW acceleration chamber. The optimized focal spot ($15 \mu m$, FWHM) in vacuum is shown in (c), the generated electron beam monitored on a lanex screen (e) before the magnet and the electron beam energy spectrum after magnet featuring $250 MeV$ electron beam monitored via another lanex screen (b). The plasma density profile diagnostics is based on a Michelson interferometer of a probe beam which is a split -off the main laser beam. The gas jet is a subsonic circular nozzle having a \qty{3}{mm} diameter.}
		\label{setup04}
\end{figure*}

\subsection{Laser Beam Focusing}
First of all, the major step in setting up LWFA experiments is focusing the laser beam in vacuum at the position of the gas target and conducting a focal spot optimization both in air and in vacuum after pumping the beamline. It is important to note that such a process has been performed with a fully operational HF-PW laser system with all pump lasers running, this is in order to avoid thermal lensing issues that affects the beam direction and collimation. However, we used multiple low-reflectivity mirrors after the last amplifier for  attenuating the laser beam for the daily alignment and focal spot characterization.  As shown in Fig. \ref{setup04} (a), a wedged beam-splitter mounted on a motorized translation stage was employed to direct the laser beam towards a high-resolution $12-bit$ CMOS camera (Phoenix $12.2 MP$, LUCID Vision LABS) without an imaging lens. The resolution of this focal spot monitoring system is the same as the pixel size of the CMOS chip itself which is $1.85 \mu m$. 
Since large-aperture ultrashort-pulse laser systems are highly sensitive to wavefront distortions, an adaptive optics (AO) system was employed in order to improve the focal spot quality at the interaction point. The AO system consisted of a deformable mirror (DM), a beam reduction optics system, and a Shack--Hartmann wavefront sensor for real-time wavefront diagnostics and correction. The wavefront correction was performed to optimize the focal spot quality. The initial wavefront aberrations of the laser beam were measured using the Shack--Hartmann sensor and analyzed through Zernike polynomial decomposition. Astigmatism and higher-order spherical aberrations were identified as the dominant contributions affecting the laser focal spot quality in ePW chamber. After optimization with the AO system, the wavefront distortions were significantly reduced, resulting in the improved focal spot which is shown in Fig. \ref{setup04}(c). We have a focal spot size of about $15 \mu m$. The horizontal and vertical line-outs through the focal spot center show nearly identical beam profiles along both axes, indicating a high degree of symmetry. An ellipticity of \num{1.01} was obtained, confirming the near-circular and high-quality focal spot. Using the measured focal spot size, an on-target laser energy of \qty{3.36} {J}, whereas we reached up to \qty{1.8}{J} $60 \%$ in the central spot,  and a pulse duration of \qty{21.3} {fs}, the peak laser intensity at focus was estimated to be ${5.86\times 10^{19}}{W/cm^2}$, corresponding to a normalized potential of $a_0= 4.4$ which is calculated from this equation $a_0 = 0.855 \lambda_0[\mu m] \sqrt{I_0 [W/cm^2]/10^{18}}$. An intensity of this level is sufficient to fully ionize helium and nitrogen gases \cite{gibbon2005short} and enables relativistic laser--plasma interactions and a LWFA of electron beams.

\subsection{Electron Beam Diagnostics}
The generated LWFA electron beam propagates in the forward direction in vacuum towards a calibrated fluorescent lanex screen for monitoring the e-beam spatial profile (angle of divergence) and pointing angle. Typically, the root-mean square (RMS) electron beams divergence and pointing angles were both $\approx$ 6 $mrad$, Fig. \ref{setup04} (e). The calibrated lanex screens provide a quantitative information on the number of electrons (beam charge). The electron beam then propagates towards a characterized 25 $cm$ (long) $\times$ 10 $cm$ (wide) $\times$ 2 $cm$ gap permanent dipole magnet having a 1.2 $Tesla$ maximum $\boldsymbol{B}$--field intensity which bends the beam, according to its energy, towards another calibrated lanex screen (located at 102.5 cm distance from the gas jet) for recording the electron energy spectrum. Electron beams having a maximum energy between 200 and 350 MeV and a total charge (of all accelerated electrons) of about $5 nC$ were produced in this commissioning experiment, Fig.\ref{setup04} (b). The magnetic field of the dipole magnet was measured over a two-dimensional spatial grid and used to simulate electron trajectories, taking into account the electron beam pointing angle  information obtained from the first lanex screen. Fig. \ref{setup04}(b) illustrates the electron trajectories through the magnet for an  electron energy range up to few hundreds of MeV. For the experimental images, the four corners of the lanex screen were identified and a perspective transformation was applied to correct for the viewing angle of the camera. The corrected image was then mapped to the known physical dimensions and position of the electron energy spectrum screen. The spatial coordinate along the electron-dispersion direction was converted into energy using interpolation of the simulated position-to-energy calibration. Because the relation between electron position and energy is nonlinear, each detector position was assigned its corresponding energy according to the calibration, rather than assuming a linear energy scale. Before extracting the spectrum, the background level was estimated and subtracted from the lanex image, and low-intensity pixels were removed using an intensity threshold. The signal was then integrated along the non-dispersive direction of the screen $S(E)=\sum_y I(E,y)$, where $I(E,y)$ is the background-corrected lanex signal. The resulting one-dimensional distribution represents the measured electron signal (intensity) as a function of energy. 

The lanex calibration procedure used to convert the recorded CCD pixel intensity (in camera counts) into an electron charge relies on calibration factors established for the imaging systems of both the e-beam profile lanex and the electron energy spectrum lanex using cross-calibration to a tritium capsule ($^3H$) of known brightness and electron ($ \beta^-$) emission. For the two imaging systems used in this experiment, a charge calibration of $0.0098 fC$count was obtained for the electron beam spectrum lanex and $0.0167fC$count for the electron beam profile lanex screen. 

\subsection{Plasma Diagnostics}
A very helpful diagnostic is the "top-view" laser-plasma imaging system (a lens, neutral density filters and a synchronized 12-bit CCD) positioned above the gas jet nozzle which is used to image the laser-produced plasma above the center of the gas jet. The Thomson-scattered laser light from the plasma free electrons (at the laser wavelength 800 nm or at the second-harmonic of the laser wavelength 400 nm) also provides a qualitative idea on the laser-plasma channel length and its alignment above the nozzle. Finally, in this campaign the plasma density was measured using a synchronized probe laser beam (21.3 fs pulse duration) which is a split-off the main beam, it crosses the laser-produced plasma above the gas jet normal to the main beam, which then propagates towards a Michelson interferometer outside the acceleration vacuum chamber, Fig. \ref{setup04} . Upon analyzing the phase-shift imposed on the probe beam due to the plasma medium and by conducting an Abel inversion (the laser-plasma channel is, "ideally" cylindrically symmetric), an interferogram provides a quantitative electron density profile as well as a shadow-graphic image of the laser-produced plasma. Figure \ref{densitycurve} (a-d), shows the interference pattern, phase shift, retrieved plasma density profile and the electron density versus the gas (helium) jet backing pressure. Electron densities in the range $5.2-16 \times 10^{18}/cm^{3}$  were generated by the $1.5 mJ$ laser pulses, which can ionize one electron per helium atom. Therefore, the real electron densities used for getting electron beams (with $3.36J$ drive laser pulses) were a factor of 2 higher than presented in Fig. \ref{densitycurve} (a-d) 
\begin{figure}[htb!]
     \centering
     \includegraphics[width=1.05\linewidth]{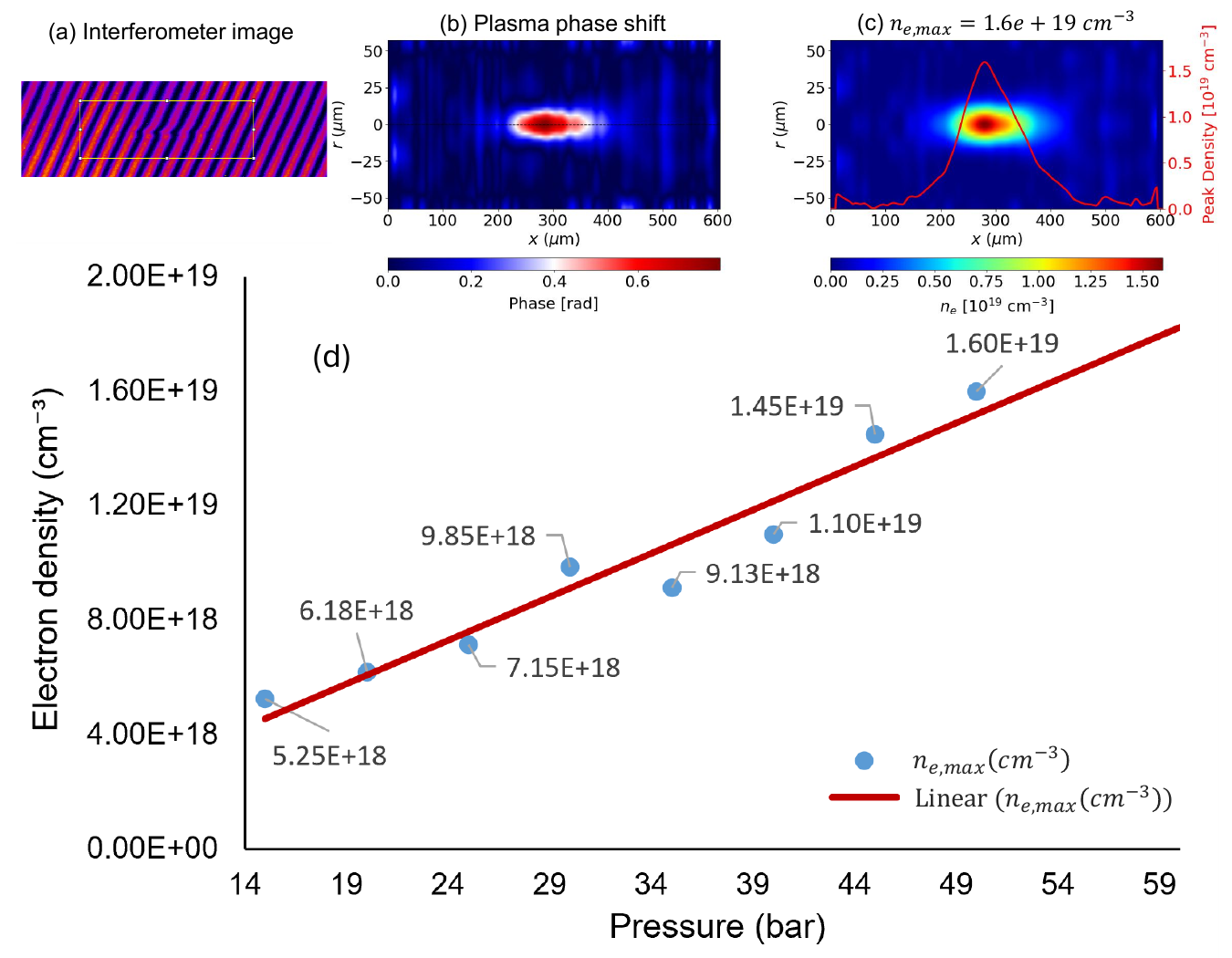}

    \caption{Electron density vs gas jet backing pressure using $1.5 mJ, 21.3fs$ laser pulses capable of ionizing one electron from the He gas jet. (a-c) show the interferogram with the plasma, phase shift and the retrived electron density after Abel inversion. (d) shows the electron density versus the backing pressure for the helium subsonic gas jet used in the current experiment.}

\label{densitycurve}
\end{figure}
\subsection{Electron Beam Generation}
Using the laser pulses and gas jet with the parameters mentioned earlier ($3.36 J, 21.3 fs, 15 \mu m$ spot size, and $3 mm$ nozzle), we produced LWFA electron beams that demonstrates the successful commissioning of the ePW beamline. Figure \ref{Espec-and-Eprofile} provides the  experimental results for the generated electron beams (divergence angle, charge and energy spectrum) at various helium gas jet backing pressures i.e. plasma densities. Electron beam generation threshold was around 10 bar, below which there was no electron generation from the gas jet nozzle that was used in this commissioning experiment. Electron beams having above 1nC of charge and a divergence angle of 15 mrad were produced at the He backing pressure of $\approx$ 18-20 bar (maximum electron density in the range $n_{e}$ $\approx$ 1--2.5 $\times 10^{19} /cm^{3}$), Fig. \ref{Espec-and-Eprofile} (a-c). 

\begin{figure*}[htb]
	\centering
	\includegraphics[width=1\linewidth]{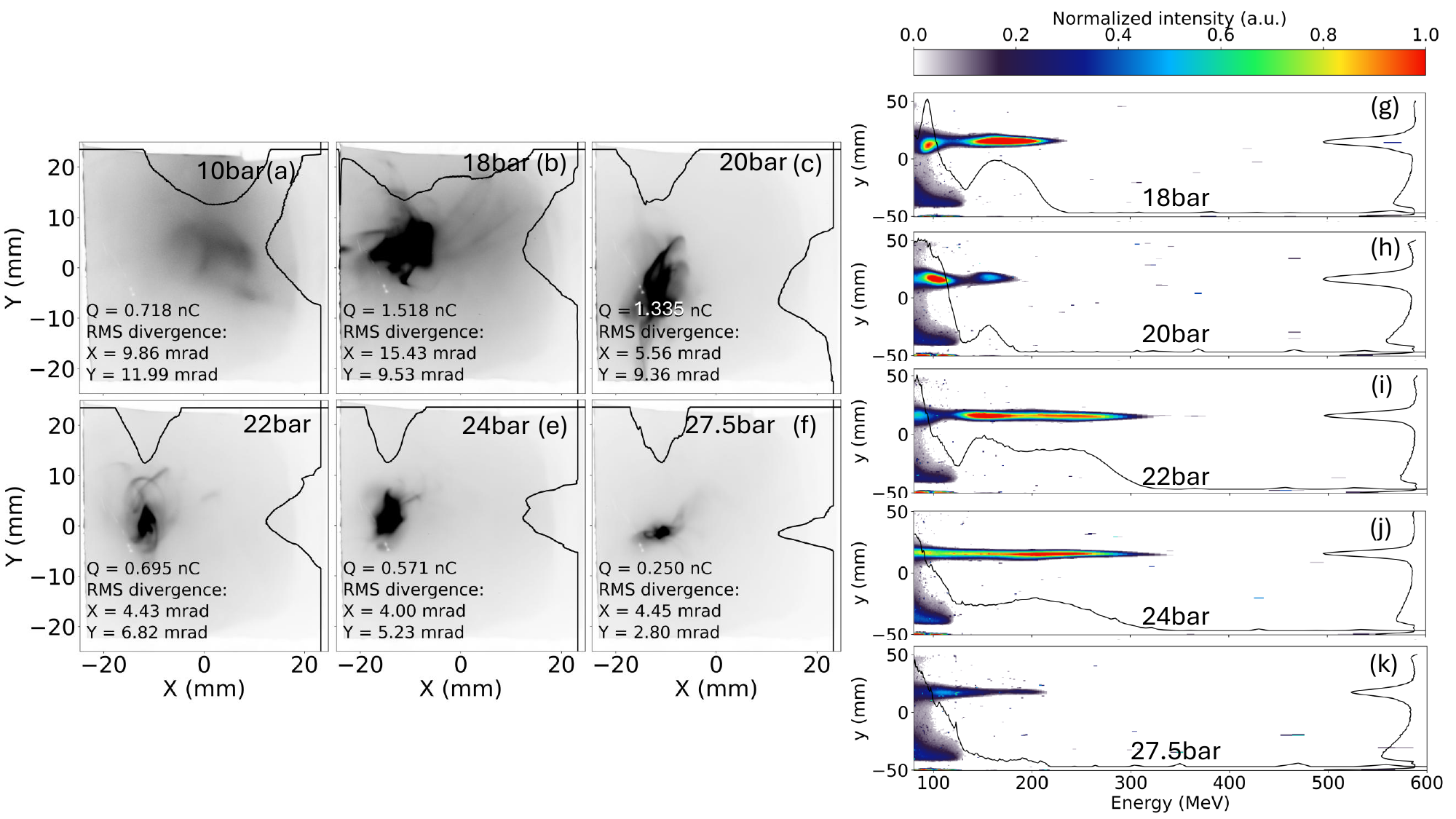}
	
	\caption{Experimental Results: electron beam spatial profile and charge vs the gas jet backing pressure, i.e. the plasma density (a)--(f). Electron beam energy vs the gas jet backing pressure (g)--(k)}
	
	\label{Espec-and-Eprofile}
\end{figure*}

The corresponding maximum electron beam energy was up to 180--210 MeV (Fig. \ref{Espec-and-Eprofile} (g-h)). Well-collimated (5 mrad (rms) divergence angle) electron beams reaching $\approx$ 300 MeV were observed at the backing pressure of 22 bar (corresponding to a plasma density $n_{e}$ $\approx$ 2.5 $\times 10^{19} /cm^{3}$) however, the electron beam charge at those high energies were only up to 7 pC (pico-Coulomb). A lot of the beam charge observed in Fig. \ref{Espec-and-Eprofile} (a-f) are for electrons $\leq$ 100 MeV which is the lower threshold for the current electron beam spectrometer. After reaching a maximum energy of $\approx$ 350 MeV Fig. \ref{Espec-and-Eprofile} (j) and an electron beam charge of about $\approx$ 1.3nC, the electron beam energy and charge dropped at higher densities, as predicted by the dephasing of electron beams and laser pump depletion at higher plasma densities. 
The observed maximum electron beam energy (350 MeV) in this experiment is within 10 \% agreement with the theoretically-predicted energy formula \cite{weilu07}, Eq. \ref{eq:weilu} and the PIC simulation results, see the theoretical section below, 
\begin{equation} \label{eq:weilu}
	\Delta(E)[GeV] \approx 1.7\bigg(\tfrac {P[TW]}{100}\bigg)^{1/3} \bigg(\tfrac {10^{18}}{n_{e}[cm^{-3}]}\bigg)^{2/3}
	\bigg(\tfrac {0.8}{\lambda[\mu m]}\bigg)^{4/3},
\end{equation}
where $P$ is the laser power, $n_{e}$ is the plasma density and $\lambda$ is the laser wavelength.  
\section{PIC modeling of LWFA with realistic laser pulses having flattop spectral and beam-profile distributions}

\subsection{Laguerre-Gaussian (LG) laser model}

In order to provide a more realistic theoretical depiction of the laser, we model the transverse beam profile of the electric field as superposition of rotationally symmetric Laguerre-Gaussian (LG) modes. Since this decomposition is equivalent to computing a Fresnel-diffraction integral, we use it to model laser propagation from the parabolic mirror to the focal spot. The beam profile in the near-field can be seen on Fig. \ref{dshot_laser}(d), which we model as a radial super-Gaussian function:
\begin{equation} \label{eq:model_beam_SG} 
	\psi(\rho) \propto \exp \left( - (\rho/w)^n \right),
\end{equation}
where $\rho = \sqrt{x^2 + y^2}$ and $n = 9.75$ is the order of the super-Gaussian acquired by manual fitting. We choose this form because it can be directly included PIC simulations in cylindrical geometry after expanding it on a LG basis \cite{mahon2013pulsemodes} with radial indices $p$,  which have the form: 
\begin{equation}   
	\label{eq:model_modeLG}
	\tilde{\phi}_{p}(\rho, w) = \tfrac{1}{w} \sqrt{\tfrac{2}{\pi}} 
	L_{p} \left( \tfrac{ 2\rho^2 }{w^2} \right) e^{-\frac{\rho^{2}}{w^{2}}},
\end{equation}
as 
\begin{equation} \label{eq:model_expandLG}
	\tilde{\psi}(\rho) \approx \sum _{p = 0}^{P} \tilde{c}_p \tilde{\phi}_p (\rho), \quad  \tilde{c}_p = 2 \pi \int_0^\infty \tilde{\psi}(\rho) \tilde{\phi}_p(\rho) \rho {\rm d}\rho 
\end{equation}
where $L_p(x)$ are the Laguerre-polynomials, $\tilde{\psi}(\rho)$ is the energy normalized profile. After truncation, the expansion error can be quantified with the norm of the coefficients:
$L_2^{({\rm err})} = 1-\sum_{p=0}^{P}\left| \tilde{c}_p \right|^2$. 

An evolving LG mode in vacuum is written as 
\begin{equation}    \label{eq:model_modeLGz}
	\phi_{p}(\rho,z)= \tilde{\phi}_{p}(\rho, w(z)) e^{-ik \tfrac{z \rho^2}{z^2+z_R^2} + i (2p+1)\arctan \left( \tfrac{z}{z_R} \right)},
\end{equation}
where $z_R = \tfrac{1}{2}k w_0^2$ is the Rayleigh-range and $w(z)=w_0 \sqrt{1+z^2/z_R^2}$. We assume that the profile $\tilde{\psi}(\rho)$ is on an ideal parabolic mirror, therefore it is multiplied with a parabolic phase which coincides with the one in Eq. (\ref{eq:model_modeLGz}). We also use the approximation that the focal distance is very large ($z \gg z_R$), so that the arctan in the Gouy-phase becomes $1/2$ in this limit. Then by including the phase information into the coefficients the beam profile becomes the following, centered at the focus ($z=0$):
\begin{equation}    \label{eq:modeLGz_field}
	\tilde{\psi}(\rho,z) \approx \sum _{p = 0}^{P} i \tilde{c}_p e^{i p \pi} \phi_p (\rho,z; w_0).
\end{equation}
We call this far-field expansion since we expanded $\psi(\rho)$ far from the focus. Additionally $w_0$ plays the role of a radial scaling parameter, we set it such that the actual beam's waist matches the experimental focal spot, we choose $w_0 = 10\mu m$ to get $\text{FWHM} = 15.567 \mu m$. This was done by hand, since $w_0$ no longer corresponds to the actual beam waist directly, due to the interference of the LG modes.

\begin{figure*}[htbp!]
	\centering
	\includegraphics[width=1\linewidth]{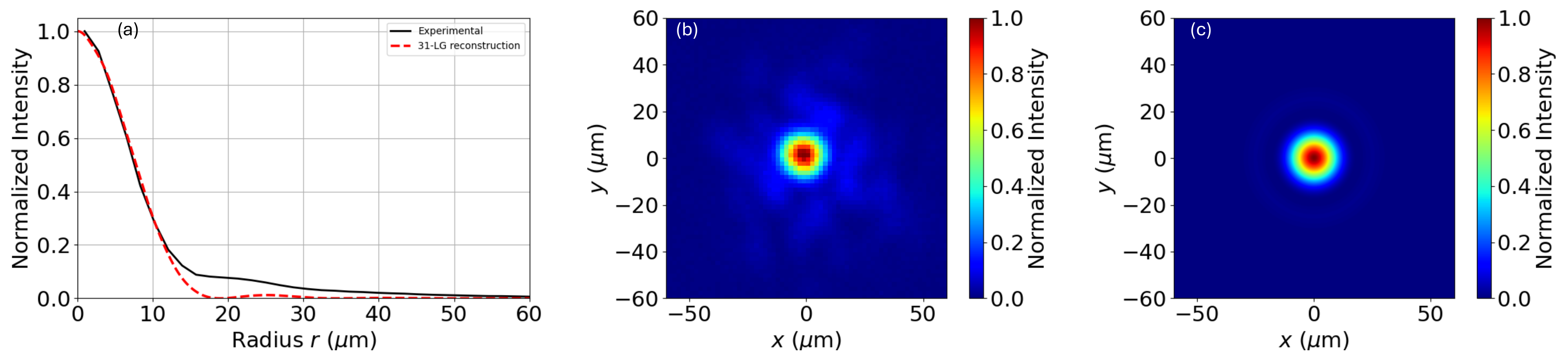}
	
	\caption{Comparison between a) the focus radial profile b)experimental and c) the LG.}
	
	\label{FOCUS_RADIAL_PROFILE_EXPERIMENTAL_and_LG}
\end{figure*}

The reconstructed focal distribution obtained from the 31-mode LG decomposition was compared with the experimentally measured focal spot Fig.\ref{FOCUS_RADIAL_PROFILE_EXPERIMENTAL_and_LG}.  The norm error of the expansion was $10^{-4}$. 
The reconstructed radial intensity profile closely follows the experimental profile within the central focal region, reproducing the characteristic width and decay of the main peak. Even though flattened Gaussian profiles introduce Airy rings, the differences become more apparent outside the central region, where the experimental profile contains larger low-intensity structure. Unfortunately, this is due to deviation from the ideal focusing geometry. Further work needs to be done to improve  wavefront experimentally, and to describe it theoretically.

We modeled the central part of the temporal envelope of the pulse as seen of Fig.  \ref{dshot_laser}(b)
\begin{equation} \label{eq:model_pulse}
	f(t) = \exp \left( - 2 \ln 2 \left(t/\tau \right)^{2.18}\right) \exp(- i 2 \pi c t/\lambda),
\end{equation}
with $\lambda = 800$nm central wavelength. We use \cite{majorosi2023tightlyfocused} to initialize laser fields by combining    the LG expansion $\tilde{\psi}(\rho,z)$ of Eq. (\ref{eq:model_modeLGz}) and  the pulse function $f(t)$ for plasma simulations. 

\begin{figure}[htb]
	\centering
	\includegraphics[width=1\linewidth, height=5.5cm]{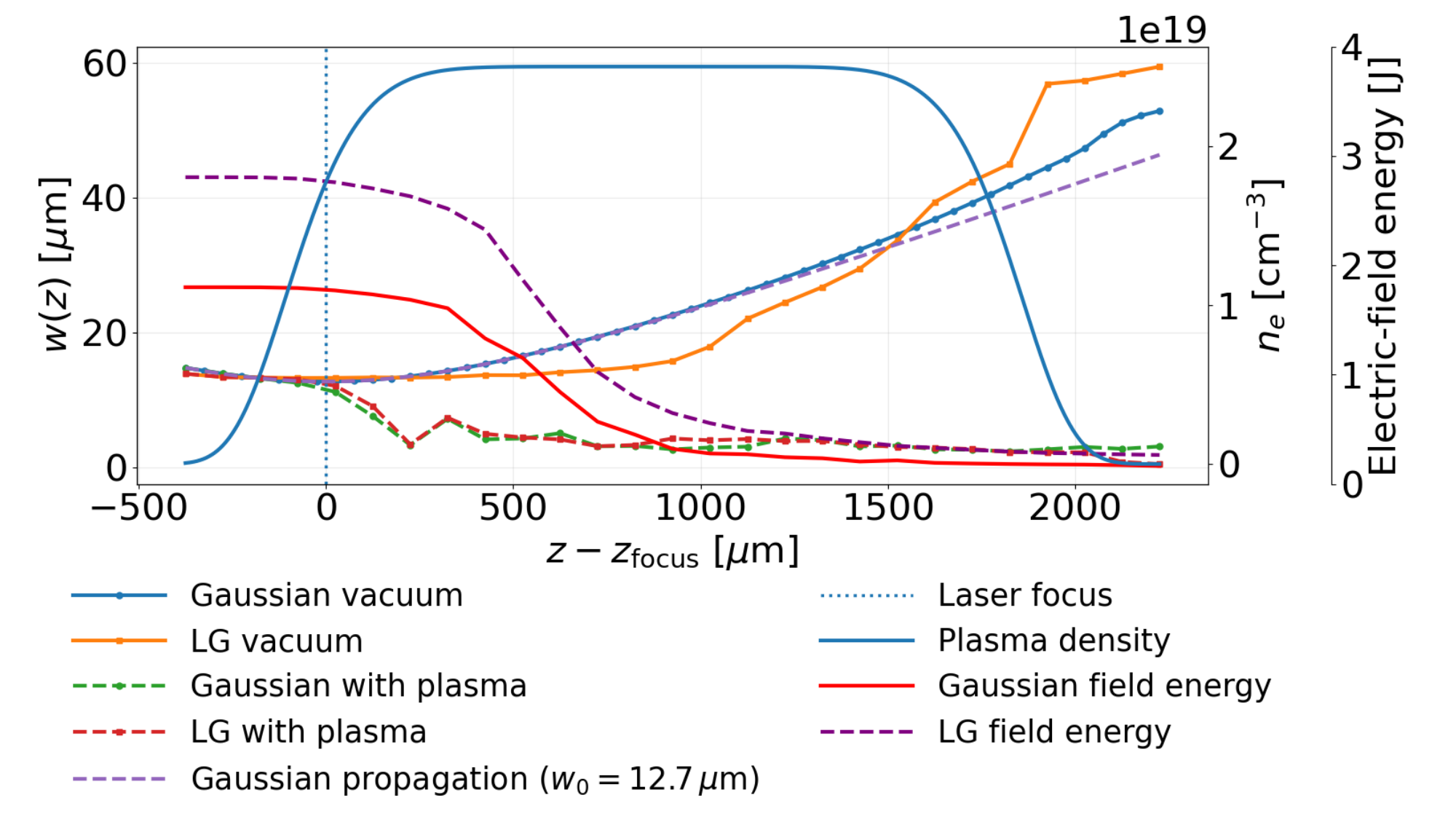}
	
	\caption {Laser evolution in both vacuum and plasma cases, the electric-field energy and the profile of plasma density in the simulation. Whereas the simulation starts at $-350 \mu$m}
	\label{laser_evolution_vacuum_plasma}
\end{figure}

\subsection{Numerical model and PIC simulation}

We model the LWFA interaction using the cylindrical version of our EXP-PIC particle-in-cell simulation code \cite{majorosi2026exponentialpic, majorosi2026exponentialpicam}, which uses real azimuthal modes to represent the electromagnetic fields, reducing the computational cost compared to the full 3D Cartesian simulations and preserving the structure of the laser fields. 

Here, we consider an idealized Gaussian and the LG expansion Eq. (\ref{eq:modeLGz_field}) of the experimentally characterized near-field transverse laser profiles. Apart from the laser field representation, the plasma and numerical parameters were kept almost identical between the two cases. This allows the influence of the experimentally reconstructed transverse structure on the wakefield and electron acceleration to be investigated independently.



The central wavelength of the laser $\lambda_0=800 nm$, a pulse duration $\tau=21.3 fs$, the beam waist for both situations are given by $w_{0GB}=12.7\mu m$ and $w_{0LGB}=10\mu m$, the energy of the laser pulse also in both cases given by $E_{GB}=1.8J$ and $E_{LGB}=2.8J$, while the focal spot position $= 250\mu m$, and the temporal profile described by \ref{eq:model_pulse}. The longitudinal grid used resolution $\delta z=40\mu m$, while the transverse grid resolution $\delta x=0.2 \mu m$. A moving simulation window was used to follow the laser pulse during propagation in plasma which is placed at $-100 \mu m$ at the beginning of the simulation and it has an extension of $40 \mu m$ in the longitudinal direction. The transverse domains extended from $-80$ to $80 \mu m$, and the speed of the moving window $0.992c$.

The electromagnetic field solver solves Maxwell's equations by using high-order spatial discretizations, with spatial orders of $24$ and $30$ specified for the transverse and longitudinal discretizations, respectively. Absorbing layers were employed at the simulation boundaries to suppress artificial field reflections, while a low-pass current filter was applied during the simulation. Plasma electrons were initialized with a reference density of $2.5\times10^{19}cm^{-3}$ and zero initial temperature. The longitudinal density profile was described by an eighth-order super-Gaussian profile with a characteristic scale length of $1mm$ and a center position of $1.25mm$. Eight electron macro-particles per cell were used according to the specified particle sampling $(z, \theta, r)$. 
During the simulation, electromagnetic fields, plasma electron density, and electron macro-particle distributions were recorded at regular propagation intervals. Subsequently, the electron distributions were used to evaluate the energy spectrum $dQ/dE$ and the angular–energy distribution $N_e/d\theta_x,dE$. Figs.\ref{G_and_LG_simulation_at_800um} and \ref{G_and_LG_simulation_at_800_1600um} show the simulation results. 

\begin{figure*}[htb]
	\centering
	\begin{minipage}{.7\textwidth}
	\includegraphics[width=1\linewidth]{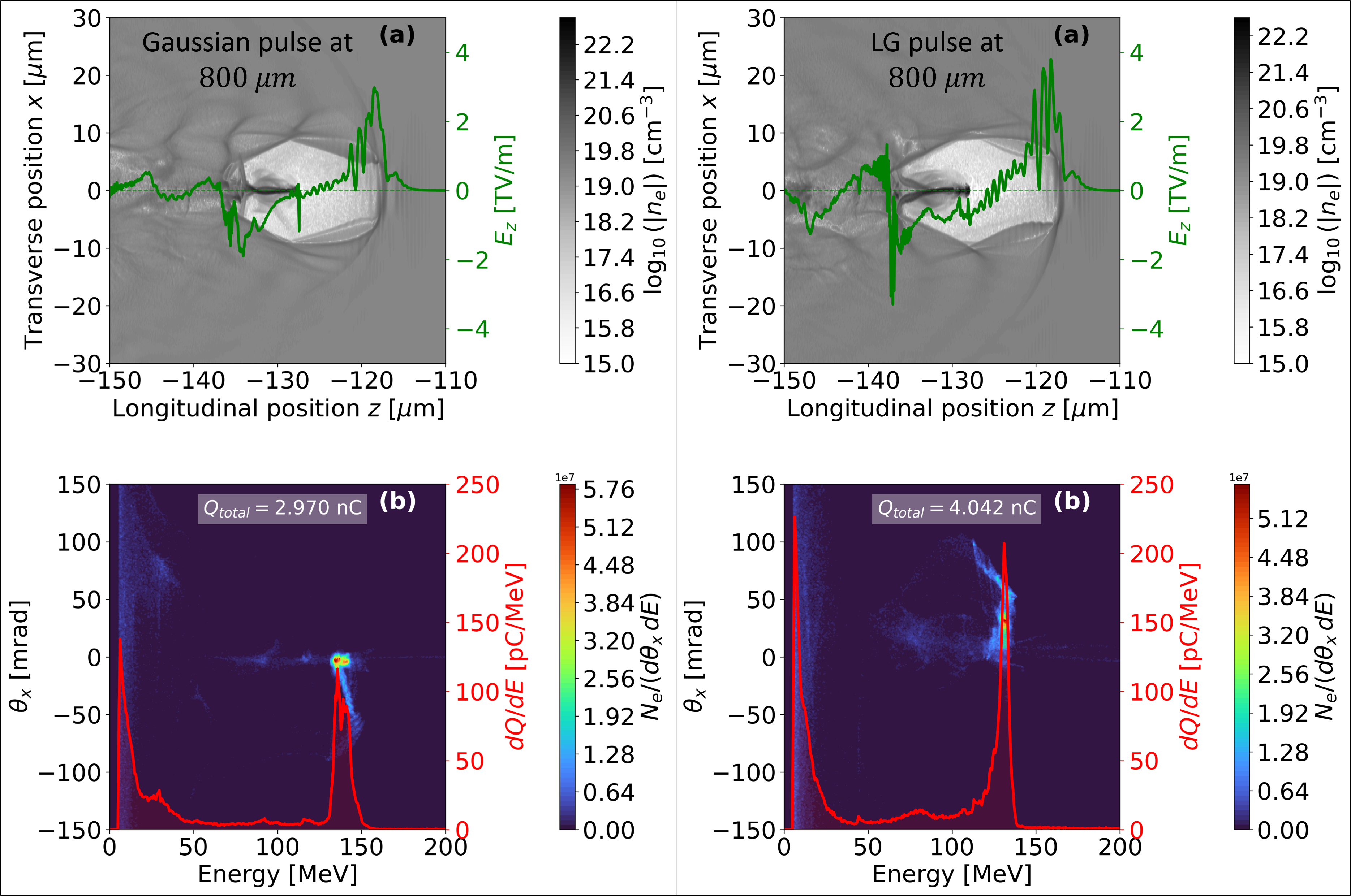}
	
	\caption{The simulation results of the Gaussian beam (left panels) side and the LG-beam (right panels) at $800 \mu m$. On every side there are $(a)$ the density distribution and the green line represents the laser field profile, $(b)$ the angular energy distribution, and the charge distribution}
	
	\label{G_and_LG_simulation_at_800um}
\end{minipage}
\end{figure*}

\begin{figure*}[htb]
	\centering
	\begin{minipage}{.7\textwidth}
	\includegraphics[width=1\linewidth]{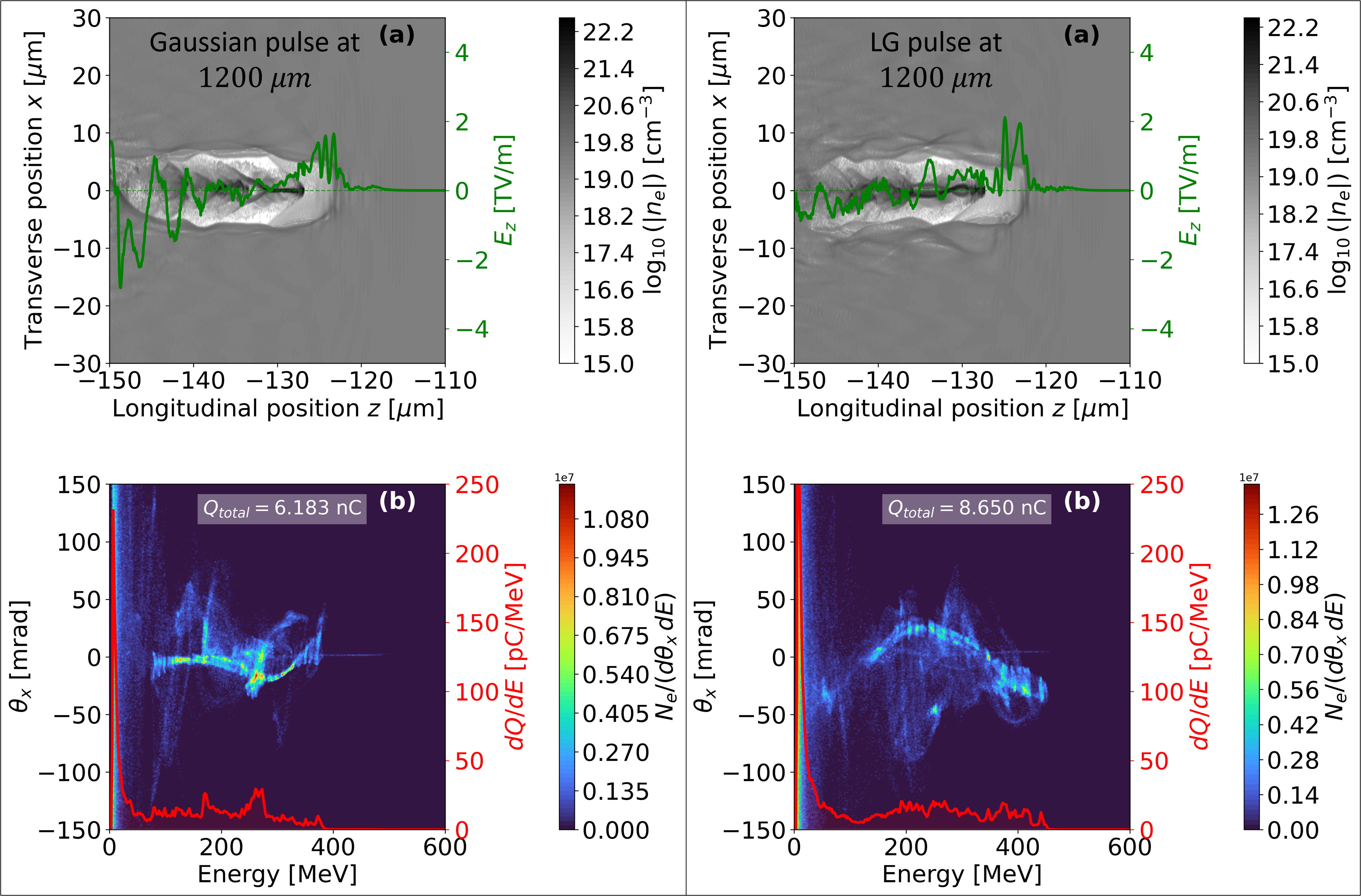}
	
	\caption{The simulation results of the Gaussian beam (left panels) and the LG beam (right panels) at $1200 \mu m$. On every side there are $(a)$ the density distribution and the green line represents the laser field profile, $(b)$ the angular energy distribution, and the charge distribution}
	
	\label{G_and_LG_simulation_at_800_1600um}
\end{minipage}
\end{figure*}

In the case of the Gaussian laser beam after $800 \mu m$ of propagation, we see electrons of lower spectral peak near 150 $MeV$ while this peak is more pronounced in the case of the LG beam, but it is located at slightly lower energy value at this  stage of acceleration. At the beginning of the density plateau $(z - z_{focus} = 300 \mu m)$ in Fig. \ref{G_and_LG_simulation_at_800um}, the laser pulse are not depleted yet and self-phase modulation is still negligible. Shortly after few $100 \mu m$, the laser pulses are both depleted and strongly dispersed, due to red-shifting \cite{zlprr26}. 

The evolution of the LG beam and the Gaussian beam in vacuum are quite different, as shown in Fig. \ref{laser_evolution_vacuum_plasma}. In the LG case the laser focuses, reaching the smallest size earlier than the Gaussian beam. While in the plasma case there is self-focusing improvement, the behavior changes significantly. At sufficiently high-laser intensity, the relativistic motion of the plasma electrons modifies the effective refractive index of the plasma. Since the laser intensity is larger near the beam axis, the relativistic electron response produces a transverse refractive-index profile that acts as an effective focusing lens. This relativistic self-focusing can counteract diffraction and reduce the transverse beam size. Consequentially, will change the interaction and electron injection processes, which are all depending on the peak laser field and intensity distribution. Whereas, the depletion distance $L_d = \frac{n_c}{n_e} \times(c \tau_L)$ approximately $\approx438 \mu m$. 
As a result, the laser propagation becomes less dominated by the initial vacuum mode structure and more strongly influenced by the nonlinear laser–plasma interaction. In the simulations, both the LG and Gaussian beams undergo pronounced self-focusing after entering the plasma, and their beam-radius evolution become substantially more similar than in vacuum. This suggests that, under the investigated plasma conditions, the nonlinear plasma response tends to reduce the difference between the propagation of the two initial transverse beam profiles.
In vacuum, the Gaussian case is approximately governed by $w_z=w_0\sqrt{1+(\tfrac{z_0}{z_r})^2}$, where $z_R=\tfrac{\pi w_0^2}{\lambda}$, so that the evolution is determined mainly by $w_0$, $\lambda$, and the focal spot position. while in the LG case its different because of the multi-fields, schematically Eq.\ref{eq:modeLGz_field} \cite{massimo26}.

In the future  we will investigate the interaction at lower densities, where the matching condition for the self-guiding is satisfied:
\begin{equation}
	\pi w_0 = \sqrt{a_0}  \lambda_{p}
\end{equation}
For a waist radius of $12 \mu m$ it means an optimal plasma density of $3\times10^{18} cm^{-3}$, which is almost 10 times smaller that the one we used in this campaign. Probably the total accelerated charge will be much lower, but the beam quality and the cut-off energy can be much higher. 

\section{Summary}

This work presents the design, commissioning, and initial performance of the ePW laser-wakefield-accelerator beamline at ELI ALPS Research Institute. The ePW is a versatile, petawatt-laser-driven LWFA user facility designed for future high-repetition-rate operation and complex laser–plasma experiments. Driven by the HF-PW laser system, the beamline combines high-vacuum infrastructure, automated motion and control systems, adaptable focusing geometries, and comprehensive electron and plasma diagnostics. During commissioning with 3.36 J, 21.3 fs laser pulses focused to a 15 $\mu$m spot onto a helium gas jet, the facility produced relativistic electron beams with energies up to approximately 350 MeV. Beam properties depended strongly on plasma density: high-charge beams exceeding 1 nC were obtained at lower energies, whereas well-collimated beams with approximately 5 mrad (rms) divergence reached about 300 MeV with charges up to 7 pC. 
In parallel, an EXP-PIC simulation framework incorporating experimentally reconstructed Laguerre–Gaussian laser profiles was developed to model laser propagation and electron acceleration. The simulations show that nonlinear plasma self-focusing reduces the differences between realistic and ideal Gaussian input profiles. These results establish ePW as a capable platform for high-energy electron-beam generation and future high-throughput LWFA applications.

\bibliography{references}
\end{document}